\documentclass[a4paper,12pt]{article}
\usepackage{amsthm,amsmath,amssymb}
\usepackage{booktabs}
\usepackage{float}
\usepackage[hidelinks]{hyperref}
\usepackage{algorithm}
\usepackage{algpseudocode}

\theoremstyle{plain}
\newtheorem{theorem}{Theorem}[section]
\newtheorem{lemma}[theorem]{Lemma}
\newtheorem{proposition}[theorem]{Proposition}
\newtheorem{corollary}[theorem]{Corollary}

\theoremstyle{definition}
\newtheorem{definition}[theorem]{Definition}
\newtheorem{remark}[theorem]{Remark}
\newtheorem{example}[theorem]{Example}

\newcommand{\F}{\mathbb F}
\newcommand{\rank}{\operatorname{rank}}
\newcommand{\nullity}{\operatorname{nullity}}
\newcommand{\HullH}{\operatorname{Hull}_{\mathrm H}}
\newcommand{\HullE}{\operatorname{Hull}_{\mathrm E}}
\newcommand{\N}{\operatorname{N}}
\newcommand{\Tr}{\operatorname{Tr}}

\begin{document}

\title{On the classification of rigid LCD codes}
\author{
Kanat Abdukhalikov \\	
Department of Mathematical Sciences, \\
UAE University, PO Box 15551, Al Ain, UAE\\
Email: abdukhalik@uaeu.ac.ae \bigskip  \\  
Duy Ho \\
Department of Mathematical Sciences, \\
UAE University, PO Box 15551, Al Ain, UAE\\ 
Email: duyho@uaeu.ac.ae \bigskip  \\   
}
\date{} 

\maketitle

\begin{abstract}
A linear complementary dual (LCD) code is rigid if every monomially
equivalent code is also LCD. We classify rigid Hermitian LCD codes over
$\mathbb F_{q^2}$ for all prime powers $q$. For $q=2$, every Hermitian
LCD code is rigid. For $q>2$, the rigid Hermitian LCD codes are precisely the coordinate subspaces. 
We use orthogonal projection matrices to classify rigid
Hermitian LCD codes and to show how to rescale any non-coordinate Hermitian LCD code to an equivalent code with one-dimensional hull.
We give bounds on the maximum attainable Hermitian hull dimension
and on the minimum number of coordinates that must be rescaled
to attain a prescribed hull dimension.
We obtain analogous results in the Euclidean case for even $q\ge4$, extending earlier results of Chen and of Bhowmick, Dalai and Mesnager. As an application, we obtain new qutrit entanglement-assisted quantum error-correcting codes that improve on the corresponding entries in Grassl's table.
\end{abstract}



\section{Introduction}
\label{sec:introduction}

Let $C$ be a linear code over a finite field.
The hull of $C$ is the intersection of $C$ with its dual.
This notion was introduced by Assmus and Key \cite{assmus1990}
in their study of the codes of finite projective planes.
Of particular interest are self-orthogonal codes, whose hull is the
whole code, and linear complementary dual (LCD) codes, whose hull is trivial.
In recent years, hulls of linear codes have attracted considerable
attention because of their applications in quantum coding theory.
In particular, the dimension of the Hermitian hull determines the
number of encoded qudits and the amount of pre-shared entanglement
in the Hermitian construction of entanglement-assisted quantum
error-correcting codes (EAQECCs), see for example \cite{guenda2018}.

In this paper, we are interested in LCD codes and how to find
equivalent codes with a prescribed hull dimension.
LCD codes were introduced by Massey \cite{massey1992} and have since been studied extensively.
Sendrier \cite{sendrier2004} showed that LCD codes meet the
Gilbert--Varshamov bound.
Further structural results on LCD codes were studied in
\cite{carlet2019a, carlet2019b}, and criteria for LCD cyclic and quasi-cyclic codes were provided in \cite{guneri2016,yang1994}.
Constructions of LCD cyclic codes, Euclidean and Hermitian LCD MDS codes, and families over small fields were described in
\cite{carlet2018a,ishizuka2023,li2017,li2024a,zhou2019}.
Quasi-cyclic constructions have been demonstrated to yield Hermitian LCD codes with good minimum distances, see
\cite{abdukhalikov2026b,abdukhalikov2026c,abdukhalikovnd,abdukhalikov2026d,aliabadi2025}.
Minimum-weight bounds and classifications were studied for
binary LCD and quaternary Hermitian LCD codes in
\cite{araya2020a,araya2022,araya2024a,araya2027,araya2024b,araya2020b}.

Much of the recent work concerns how the hull dimension varies
within the monomial equivalence class of a code.
An important development was obtained in 2018 by Carlet, Mesnager,
Tang, Qi and Pellikaan \cite{carlet2018b}, who proved that every
linear code over $\mathbb F_q$, with $q>3$, is monomially equivalent
to a Euclidean LCD code, and every linear code over
$\mathbb F_{q^2}$, with $q>2$, is monomially equivalent to a
Hermitian LCD code.
Luo, Ezerman, Grassl and Ling \cite{luo2024} subsequently showed
that a linear code over $\mathbb F_{q^2}$, with $q>2$ and
Hermitian hull dimension $h$, is monomially equivalent to a code
with Hermitian hull dimension $\ell$ for every $0\le\ell\le h$.
Together, these results settle the hull-reduction problem in these settings, showing that the hull dimension can always be decreased to any smaller value.
More generally, the problem of determining all hull dimensions attained under equivalence was formulated by Hao Chen in 2023 \cite{chen2023} as the hull-variation problem.
Hull variation has also been studied for symplectic hulls \cite{abdukhalikov2026a,li2024b} and for vector rank-metric codes \cite{ho2026a,ho2026b}.

The problem of increasing the hull dimension is less understood.
Its first instance is to determine whether an LCD code is
equivalent to a code with a one-dimensional hull.
Chen \cite[Theorem~4.1]{chen2023} considered this question for Euclidean LCD codes over $\mathbb F_q$, where $q\ge4$ is an even prime power.
He proved that such an equivalent code exists under additional
assumptions on the minimum distances of the code and its dual
and on their shortenings at a coordinate.
More recently, Bhowmick, Dalai and Mesnager \cite{bhowmick2026}
obtained further sufficient conditions for increasing the
Euclidean hull dimension over extensions of the binary field.

Following Chen \cite{chen2023}, an LCD code is called
\emph{rigid} if every code monomially equivalent to it is LCD.
Thus rigid LCD codes are precisely those for which the hull
dimension cannot be increased from zero.
In this paper, we completely classify rigid Hermitian LCD codes over
$\mathbb F_{q^2}$ for all prime powers $q$.
When $q=2$, every nonzero element of $\mathbb F_4$ has norm one, so
monomial equivalence preserves the Hermitian hull dimension and every
Hermitian LCD code over $\mathbb F_4$ is rigid.
For every $q>2$, we prove that a linear code over $\mathbb F_{q^2}$ is
rigid Hermitian LCD if and only if it is a coordinate subspace, that
is, a subspace spanned by a subset of the standard coordinate vectors.
Consequently, every linear code over $\mathbb F_{q^2}$, with $q>2$,
that is not a coordinate subspace is monomially equivalent to a code
with a one-dimensional Hermitian hull.

To establish these results, we study Hermitian hull variation for $q>2$
using the orthogonal projection matrix of an LCD representative.
We show that the Hermitian hull dimension of any monomially equivalent
code is determined by the nullity of a diagonally shifted principal
submatrix of this projection matrix.
The maximum Hermitian hull dimension in the equivalence class is 
the largest nullity among these shifted submatrices.
Using the same projection matrix, we characterize rigid Hermitian LCD
codes and bound how many coordinates must be rescaled to obtain a one-dimensional hull from a non-coordinate Hermitian LCD code.

We also study two quantities associated with Hermitian hull variation.
For a code $C$ with a standard-form generator matrix $[I_k\mid A]$,
we show that the maximum attainable hull dimension $h_{\max}(C)$
is at most $\rank A$ and characterize when equality holds.
For a fixed Hermitian LCD code $C$, we study the minimum number
$m_C(h)$ of coordinates that must be rescaled to attain hull dimension $h$.
We characterize when $m_C(h)=h$ and construct codes for which
$m_C(h)=h^2$, showing that any uniform upper bound must grow at
least quadratically in $h$.

For $q=2^m\ge 4$, the same projection-matrix approach describes
Euclidean hull variation and shows that the rigid Euclidean LCD codes
are precisely the coordinate subspaces. Every other Euclidean LCD code
can be rescaled in at most two coordinates to obtain a code with a
one-dimensional Euclidean hull. This extends the existence results of
Chen \cite[Theorem~4.1]{chen2023} and Bhowmick, Dalai and Mesnager
\cite[Theorem~3.3 and Corollary~4.5]{bhowmick2026} to all non-coordinate
Euclidean LCD codes in even characteristic with $q\ge 4$.

We demonstrate our results with an application to the construction
of qutrit EAQECCs.
If an $[n,k,d]_9$ linear code exists with $1\le k<n$ and $d\ge2$,
then there exists an EAQECC with parameters
\[
 [[n,k-1,\ge d;n-k-1]]_3.
\]
The result holds for any Hermitian hull dimension of the original code.
Applying it to known linear codes over $\mathbb F_9$,
we obtain new qutrit EAQECCs that improve on the parameters of the
corresponding entries in Grassl's table \cite{grassl2026}.

The paper is organized as follows.
Section~\ref{sec:preliminaries} is the preliminary section.
Section~\ref{sec:hull-variation} gives the projection formula for Hermitian
hull variation and studies bounds on the maximum attainable hull dimension
and on the minimum number of coordinates that must be rescaled to attain
a prescribed hull dimension.
Section~\ref{sec:hermitian} classifies rigid Hermitian LCD codes.
Section~\ref{sec:euclidean} considers Euclidean hull variation and rigidity in even characteristic and compares the results with earlier work on increasing the Euclidean hull dimension.
Section~\ref{sec:qutrit} demonstrates applications to the construction of qutrit EAQECCs.

All computations in this paper have been carried out with the computer algebra system MAGMA V2.29-7 \cite{bosma1997}.
The MAGMA scripts used for the computations are provided as supplementary material and are available
from the authors upon request.

 \section{Preliminaries}
\label{sec:preliminaries}

Throughout the paper, for a positive integer $n$, we denote
$[n]:=\{1,\ldots,n\}$. For $R,K\subseteq[n]$, we define
$R^c:=[n]\setminus R$, and write $X[R,K]$ for the $|R|\times|K|$
submatrix of an $n\times n$ matrix $X$ on rows $R$ and columns $K$, so that $X[R,R]$ is the principal submatrix on
$R$. For a matrix $Y$ over a field $F$, write $\operatorname{row}(Y)$
for its row space, and when $Y$ is $m\times m$, write
$\ker(Y)=\{u\in F^m:uY=0\}$ for its kernel and
$\nullity(Y)=\dim_F\ker(Y)$ for its nullity.

\subsection{Linear codes and hull variation}
\label{subsec:basics}

Let $q$ be a prime power, and let $\F_q\subseteq\F_{q^2}$ be the
finite fields with $q$ and $q^2$ elements. The conjugation map of
$\F_{q^2}$ over $\F_q$ is $a\mapsto\overline{a}:=a^q$; thus
$\overline{a}=a$ if and only if $a\in\F_q$. Write
$\N(\lambda)=\lambda^{q+1}$ for the norm from $\F_{q^2}$ to $\F_q$.
The norm map $\F_{q^2}^*\to\F_q^*$ is surjective.

For a matrix $A=(A_{ij})$ over $\F_{q^2}$, we write
$\overline{A}=(A_{ij}^q)$ for its entrywise conjugate and
$A^T=(A_{ji})$ for its transpose. The Hermitian adjoint (or conjugate
transpose) of $A$ is defined by
\[
 A^{\dagger}=\overline{A}^{\,T}.
\]
A square matrix $A$ over $\F_{q^2}$ is called \emph{Hermitian} if
$A^{\dagger}=A$.

Let $x,y\in\F_{q^2}^n$. The Hermitian inner product is defined by
\[
 \langle x,y\rangle_H = xy^{\dagger} = \sum_{i=1}^n x_i\overline{y_i}.
\]
For a subset $S\subseteq\F_{q^2}^n$, its Hermitian orthogonal
complement is
\[
 S^{\perp_H}
 = \{u\in\F_{q^2}^n : \langle u,x\rangle_H = 0\text{ for every }x\in S\}.
\]
A linear code $C$ of length $n$ over $\F_{q^2}$ is a subspace of
$\F_{q^2}^n$, and its elements are called codewords. If $\dim C=k$,
we call $C$ an $[n,k]_{q^2}$ code. The Hamming weight
$\operatorname{wt}(c)$ of $c\in C$ is the number of its nonzero
coordinates, and for $C\ne\{0\}$, the minimum distance of $C$ is
\[
 d(C) = \min\{\operatorname{wt}(c) : 0\ne c\in C\}.
\]
An $[n,k]_{q^2}$ code with minimum distance $d$ is called an
$[n,k,d]_{q^2}$ code. The subspace $C^{\perp_H}$ is called the
\emph{Hermitian dual} of $C$. The \emph{Hermitian hull} of $C$ is
\[
 \HullH(C) = C\cap C^{\perp_H},
\]
and $C$ is called \emph{Hermitian LCD} if $\HullH(C)=\{0\}$.

For a nonzero $[n,k]_{q^2}$ code $C$, a \emph{generator matrix} of $C$
is a matrix $G\in\F_{q^2}^{k\times n}$ whose rows form a basis of $C$.
In particular, $\rank(G)=k$, and every codeword $c\in C$ has a unique
representation $c=yG$ with $y\in\F_{q^2}^k$. The Hermitian Gram matrix
of $G$ is $\Omega=GG^{\dagger}$, which is a Hermitian matrix. A
codeword $c=yG$ lies in $C^{\perp_H}$ if and only if $cG^{\dagger}=0$,
that is, $y\Omega=0$, or equivalently $y\in\ker(\Omega)$. Hence the
map $y\mapsto yG$ is a linear isomorphism from $\ker(\Omega)$ onto
$\HullH(C)$, and
\begin{equation}\label{eq:gram-hull}
 \dim\HullH(C)=\nullity(\Omega)=k-\rank(GG^{\dagger}).
\end{equation}
In particular, $C$ is Hermitian LCD if and only if its Gram matrix
$\Omega=GG^{\dagger}$ is nonsingular.

Analogously, for a linear code $C\leq\F_q^n$ (an $[n,k]_q$ or
$[n,k,d]_q$ code when $\dim C=k$ and $d(C)=d$), the \emph{Euclidean
dual} $C^{\perp_E}$ and \emph{Euclidean hull}
$\HullE(C)=C\cap C^{\perp_E}$ are defined using the Euclidean inner
product $\langle x,y\rangle_E=xy^T$ in place of $xy^{\dagger}$, and
$C$ is \emph{Euclidean LCD} if $\HullE(C)=\{0\}$. If $G$ is a
generator matrix of a nonzero $[n,k]_q$ code $C$, then
\begin{equation}\label{eq:euclidean-gram-hull}
 \dim\HullE(C)=k-\rank(GG^T),
\end{equation}
and $C$ is Euclidean LCD if and only if its Gram matrix $\Omega=GG^T$
is nonsingular.

Two linear codes $C,D\leq\F_q^n$ (or $\F_{q^2}^n$) are \emph{monomially
equivalent} if $D=(CM)P$ for some nonsingular diagonal matrix $M$
and permutation matrix $P$. Following \cite{chen2023}, for
$C\leq\F_{q^2}^n$, we write
\begin{align*}
 \mathcal H_H(C) &:=\{\dim\HullH(D):D\text{ is monomially equivalent to }C\}, 
\end{align*}
and define $h_{\max}(C)  :=\max\mathcal H_H(C).$
For $q>2$, the hull-reduction theorem in \cite{luo2024} implies that
\begin{equation}\label{eq:general-attainable-hulls}
 \mathcal H_H(C)=\{0,1,\ldots,h_{\max}(C)\}.
\end{equation} 

A code $C\leq\F_{q^2}^n$ is \emph{rigid Hermitian LCD} if
$\mathcal H_H(C)=\{0\}$, that is, every code monomially equivalent to
$C$ is Hermitian LCD. Similarly, $C\leq\F_q^n$ is \emph{rigid
Euclidean LCD} if every code monomially equivalent to it is Euclidean
LCD. 
A Hermitian (resp.\ Euclidean) LCD code monomially equivalent to $C$
is called a \emph{Hermitian} (resp.\ \emph{Euclidean}) \emph{LCD
representative} of $C$. When $q>2$ (resp.\ $q>3$), every linear code
over $\F_{q^2}$ (resp.\ $\F_q$) admits a Hermitian (resp.\ Euclidean)
LCD representative (see \cite{carlet2018b}).
Note also that $\mathcal H_H(\{0\})=\mathcal H_H(\F_{q^2}^n)=\{0\}$.

Since coordinate permutations preserve the Hermitian hull dimension
\cite[Lemma~5]{luo2024}, every dimension in $\mathcal H_H(C)$ is
attained by a diagonal rescaling $CM$. Writing $g_1,\ldots,g_n$ for
the columns of a generator matrix $G$ of a nonzero code
$C\leq\F_{q^2}^n$, we have
$\Omega=GG^{\dagger}=\sum_{i=1}^n g_ig_i^{\dagger}$, and for
$M=\operatorname{diag}(\lambda_1,\ldots,\lambda_n)$ with
$\lambda_i\in\F_{q^2}^*$,
\begin{equation}\label{eq:gram-sum}
 (GM)(GM)^{\dagger}=\sum_{i=1}^n\N(\lambda_i)\,g_ig_i^{\dagger}
 =\Omega+\sum_{i=1}^n\bigl(\N(\lambda_i)-1\bigr)g_ig_i^{\dagger}.
\end{equation}
Moreover, for any nonsingular diagonal matrix $M$, we have
$(CM)^{\perp_H}=C^{\perp_H}(M^{\dagger})^{-1}$ and hence
\begin{equation}\label{eq:dual-hull}
 \HullH(CM)=\HullH\bigl((CM)^{\perp_H}\bigr)
 =\HullH\bigl(C^{\perp_H}(M^{\dagger})^{-1}\bigr),
\end{equation}
which implies $\mathcal H_H(C)=\mathcal H_H(C^{\perp_H})$ and
$h_{\max}(C)=h_{\max}(C^{\perp_H})$.

\subsection{Coordinate subspaces and projection matrices}
\label{subsec:projectors}

A \emph{coordinate subspace} of $\F_{q^2}^n$ (or $\F_q^n$) is a
subspace of the form
\[
 C=\bigoplus_{i\in I}\langle e_i\rangle, \qquad I\subseteq[n],
\]
where $e_1,\ldots,e_n$ are the standard coordinate vectors.
Equivalently, after a coordinate permutation, $C$ has a generator
matrix of the form $[I_k\mid0]$ when $k=\dim C\geq1$ (with $C=\{0\}$
when $I=\varnothing$). Every coordinate subspace satisfies $CM=C$ for
all nonsingular diagonal matrices $M$ and is both rigid Hermitian LCD
and rigid Euclidean LCD.

Let $C$ be a Hermitian LCD $[n,k]_{q^2}$ code with $k\geq1$, and let
$G$ be a generator matrix of $C$. Since $C\cap C^{\perp_H}=\{0\}$, we
have $\F_{q^2}^n=C\oplus C^{\perp_H}$, so every $x\in\F_{q^2}^n$ has a
unique decomposition $x=c+c^{\perp}$ with $c\in C$ and
$c^{\perp}\in C^{\perp_H}$. By~\eqref{eq:gram-hull}, the Gram matrix
$\Omega=GG^{\dagger}$ is nonsingular, and we set
\[
 P=G^{\dagger}\Omega^{-1}G.
\]
If $c=yG\in C$, then $cP=yGG^{\dagger}\Omega^{-1}G=yG=c$, while if
$c^{\perp}\in C^{\perp_H}$, then $c^{\perp}P=0$ since
$c^{\perp}G^{\dagger}=0$. Hence, for every
$x=c+c^{\perp}\in\F_{q^2}^n$,
\[
 xP=c,\qquad x(I_n-P)=c^{\perp}.
\]
Thus right-multiplication by $P$ is the orthogonal projection from
$\F_{q^2}^n$ onto $C$ along $C^{\perp_H}$. 
This is the Hermitian analogue of
Massey's orthogonal projector in  his
original paper on LCD codes \cite[Proposition~1]{massey1992}. 
In particular, $P$ depends only on $C$ (and not on the choice of $G$),
and satisfies
\[
 P^2=P,\qquad P^{\dagger}=P,\qquad \operatorname{row}(P)=C,\qquad
 P_{ii}\in\F_q\quad(1\leq i\leq n).
\]
We call $P$ the \emph{(Hermitian) projection matrix} of $C$.

Similarly, when $C$ is a Euclidean LCD $[n,k]_q$ code with $k\geq1$,
generator matrix $G$, and Gram matrix $\Omega=GG^T$, the matrix
$P=G^T\Omega^{-1}G$ represents the orthogonal projection of $\F_q^n$
onto $C$ along $C^{\perp_E}$ \cite[Proposition~1]{massey1992}. It
depends only on $C$, satisfies $P^2=P$, $P^T=P$, and
$\operatorname{row}(P)=C$, and is called the \emph{(Euclidean) projection matrix}
of $C$.

We have the following characterization of coordinate subspaces in terms of projection matrices.
\begin{lemma}\label{lem:projector-coordinate}
A nonzero Hermitian (respectively, Euclidean) LCD code is a
coordinate subspace if and only if its corresponding projection matrix $P$ is diagonal.
\end{lemma}

\begin{proof}
We consider only the Hermitian case as the Euclidean case is similar. If
$C=\bigoplus_{i\in I}\langle e_i\rangle$ with $I\ne\varnothing$, then
$e_i\in C$ for $i\in I$ and $e_j\in C^{\perp_H}$ for $j\notin I$.
Hence $e_iP=e_i$ for $i\in I$ and $e_jP=0$ for $j\notin I$, so $P$ is
diagonal. Conversely, if $P$ is diagonal, then $P^2=P$ forces
$P_{ii}\in\{0,1\}$ for every $i\in[n]$, and
$C=\operatorname{row}(P)=\bigoplus_{P_{ii}=1}\langle e_i\rangle$ is a
coordinate subspace.
\end{proof}

\section{Hermitian hull variation from an LCD representative}
\label{sec:hull-variation}

We fix a nonzero Hermitian LCD code $C$ and study the Hermitian hulls of codes within its monomial equivalence class. To analyze the hull dimension and determine $h_{\max}(C)$, it is sufficient to consider diagonal rescalings $CM$, since coordinate permutations preserve the Hermitian hull dimension. We first express the hull of $CM$ in terms
of the projection matrix of $C$. We then give bounds on the maximum
attainable hull dimension and study the minimum number of rescaled coordinates
needed to attain a prescribed hull dimension.

\subsection{Hermitian hulls under diagonal rescaling}

 Let $M=\operatorname{diag}(\lambda_1,\ldots,\lambda_n)$. By
\eqref{eq:gram-sum}, rescaling coordinate $i$ multiplies its
contribution to the Gram matrix by $\N(\lambda_i)$. 
Thus, whenever
$\N(\lambda_i)=1$, replacing $\lambda_i$ by $1$ does not change the Gram matrix and the hull dimension. 
This motivates the following definition where we only consider coordinates with $\N(\lambda_i)\ne1$.

\begin{definition}\label{def:coord-changes}
Let $M=\operatorname{diag}(\lambda_1,\ldots,\lambda_n)$ be a
nonsingular diagonal matrix over $\F_{q^2}$, and define
\[
 R:=R(M)=\{i\in[n]:\N(\lambda_i)\ne1\}.
\]
We call  $|R|$ the \emph{number of (norm) changes} in $M$.
\end{definition}

If $R=\varnothing$, then $MM^\dagger=I_n$, so $C$ and $CM$ have the
same Hermitian hull dimension. When $q=2$, every element of
$\F_4^*$ has norm $1$, so $R=\varnothing$ for every diagonal rescaling.
We therefore assume $q>2$.

\begin{theorem}\label{thm:general-projection-nullity}
Let $C\leq\F_{q^2}^n$ be a nonzero Hermitian LCD code with projection
matrix $P$. Let $M=\operatorname{diag}(\lambda_1,\ldots,\lambda_n)$
be a nonsingular diagonal matrix with $R=R(M)\ne\varnothing$, and let
\[ A=\operatorname{diag}\bigl((1-\N(\lambda_i))^{-1}\bigr)_{i\in R}.
\]
Then the map
\[
 \Psi\colon \ker\bigl(P[R,R]-A\bigr)\longrightarrow\HullH(CM),
 \qquad u\longmapsto uP[R,[n]]M,
\]
is a linear isomorphism.
\end{theorem}

\begin{proof}
Let $E=I_n[R,[n]]$. It is readily checked that
\[
 EP=P[R,[n]],\qquad EPE^T=P[R,R],\qquad
 MM^\dagger=I_n-E^TA^{-1}E.
\]
Let $W=\{v\in C:vM\in\HullH(CM)\}$. We factor $\Psi$ as
$\Psi_2\circ\Psi_1$, where
\[
\Psi_1\colon \ker(P[R,R]-A) \longrightarrow W,
\qquad u \longmapsto uEP,
\]
and
\[
\Psi_2\colon W \longrightarrow \HullH(CM),
\qquad v \longmapsto vM.
\]
Since $M$ is invertible, $\Psi_2$ is an isomorphism. It remains to show that $\Psi_1$ is well defined and is an
isomorphism.

For $v\in C$, we have $v\in W$ if and only if
$vMM^\dagger\in C^{\perp_H}$, equivalently $vMM^\dagger P=0$.
Since $MM^\dagger=I_n-E^TA^{-1}E$ and $vP=v$, it follows that, for $v \in C$,
\begin{equation}\label{eq:W-membership}
 v\in W \quad\Longleftrightarrow\quad v=vE^TA^{-1}EP.
\end{equation}

Let $u\in\ker(P[R,R]-A)$ and  $v:=\Psi_1(u)=uEP$. Then
$v\in\operatorname{row}(P)=C$. Restricting $v$ to $R$ gives
\[
 vE^T=uEPE^T=uP[R,R]=uA.
\]
So $u=vE^TA^{-1}$. Substituting this into $v=uEP$ gives \eqref{eq:W-membership},
so $v\in W$. This proves that $\Psi_1$ is well defined, and the
formula $u=vE^TA^{-1}$ shows that it is injective.

To prove that $\Psi_1$ is surjective, we now let $v\in W$ and $u=vE^TA^{-1}$.
By \eqref{eq:W-membership}, we have $v=uEP$, and hence
\[
 uP[R,R]=uEPE^T=vE^T=uA.
\]
Thus $u\in\ker(P[R,R]-A)$ and $\Psi_1(u)=v$.
Therefore $\Psi_1$ is an isomorphism, and so is
$\Psi=\Psi_2\circ\Psi_1$.
\end{proof}

By~\eqref{eq:dual-hull}, $h_{\max}(C)=h_{\max}(C^{\perp_H})$.
Thus, in determining $h_{\max}(C)$ for an $[n,k]_{q^2}$ code $C$, we may assume $k\leq n/2$ by passing to its Hermitian dual if necessary.

\begin{corollary}\label{cor:general-hull-variation}
Let $C$ be an $[n,k]_{q^2}$ code with
$1\leq k\leq n/2$. Fix a Hermitian LCD representative $C_0$ with
projection matrix $P$. For every diagonal rescaling $M$ with
$R=R(M)\ne\varnothing$ and $A$ as in
Theorem~\ref{thm:general-projection-nullity}, we have
\begin{equation}\label{eq:general-principal-nullity}
 \dim\HullH(C_0M)=\nullity\bigl(P[R,R]-A\bigr)\leq |R|.
\end{equation}
Moreover,
\begin{equation}\label{eq:general-max-principal}
h_{\max}(C)
=\max_{\substack{\varnothing\ne R\subseteq[n-1]\\
                 a_i\in\F_q\setminus\{0,1\},\ i\in R}}
 \nullity\bigl(P[R,R]-\operatorname{diag}(a_i)_{i\in R}\bigr).
\end{equation}
\end{corollary}

\begin{proof}
Taking dimensions in Theorem~\ref{thm:general-projection-nullity}
gives~\eqref{eq:general-principal-nullity}, since $P[R,R]-A$ has order $|R|$.
To compute $h_{\max}(C)$, we may normalize the last diagonal entry of $M$ to $1$, so that $R\subseteq[n-1]$.
Conversely, every choice
of $R$ and $(a_i)_{i\in R}$ in~\eqref{eq:general-max-principal}
is realized with some $M$ by choosing $\lambda_i$ of norm $1-a_i^{-1}$ on $R$
and setting $\lambda_i=1$ elsewhere. Such scalars exist by
surjectivity of the norm map.
This proves~\eqref{eq:general-max-principal}.
\end{proof}

\begin{remark}\label{rem:general-hull-variation}
Let $G$ be a generator matrix of the LCD representative $C_0$.
By~\eqref{eq:gram-sum} and the surjectivity of the norm map,
we can also calculate
\begin{equation}\label{eq:general-max-gram}
 h_{\max}(C)
 = k-\min_{(s_1,\ldots,s_{n-1})\in(\F_q^*)^{n-1}}
   \rank\!\left(G\operatorname{diag}(s_1,\ldots,s_{n-1},1)G^\dagger\right),
\end{equation}
where the norm scalar $s_n=1$ is normalized. 
After omitting the all-one vector $\mathbf{1}_{n-1}=(1,\ldots,1)$, formulas~\eqref{eq:general-max-principal}  and~\eqref{eq:general-max-gram} have the same search space, which is $(\F_q^*)^{n-1}\setminus\{\mathbf{1}_{n-1}\}$.

Once $P$ is known, the two formulas are different in the size of the matrices considered. 
Formula~\eqref{eq:general-max-gram} minimizes
the rank of $k\times k$ weighted Gram matrices, while
\eqref{eq:general-max-principal} maximizes the nullity of
$|R|\times|R|$ shifted principal submatrices of $P$.
If we consider only sets $R$ with $|R|<k$, then
\eqref{eq:general-max-principal} uses smaller matrices than
\eqref{eq:general-max-gram}, but the resulting maximum is only
a lower bound on $h_{\max}(C)$.
\end{remark}

We now consider the case $q=3$. Over $\F_9$, we have $\F_3^*=\{1,-1\}$. Hence, for a nonsingular diagonal matrix $M=\operatorname{diag}(\lambda_1,\ldots,\lambda_n)$ over
$\F_9$, the set $R=R(M)$ determines the norm of each rescaling factor.
We have $\N(\lambda_i)=-1$ for $i\in R$ and
$\N(\lambda_i)=1$ for $i\notin R$.
In particular, when $R\ne\varnothing$, the matrix $A$ in
Theorem~\ref{thm:general-projection-nullity} is $-I_{|R|}$. 

Fix $\eta\in\F_9^*$ with $\N(\eta)=-1$, and
for $R\subseteq[n]$ let $M_R$ be the diagonal matrix with entry $\eta$
on $R$ and $1$ on $R^c$. By~\eqref{eq:gram-sum}, every diagonal
rescaling $M$ with $R(M)=R$ yields the same Hermitian hull dimension as
$M_R$.

\begin{corollary}\label{cor:F9-hull-variation}
Let $C$ be an $[n,k]_9$ code with $1\leq k\leq n/2$. Fix a Hermitian
LCD representative $C_0$ with projection matrix $P$, and let
$S=I_n+P$. For every nonempty $R\subseteq[n]$, the map
\[
 \ker\bigl(S[R,R]\bigr)\longrightarrow\HullH(C_0M_R),
 \qquad u\longmapsto uP[R,[n]]M_R,
\]
is a linear isomorphism, and
\[
 \dim\HullH(C_0M_R)=\nullity\bigl(S[R,R]\bigr)\leq |R|.
\]
Moreover,
\[
 h_{\max}(C)=\max_{\varnothing\ne R\subseteq[n-1]}\nullity\bigl(S[R,R]\bigr).
\]
\end{corollary}

\begin{proof}
For every nonempty $R\subseteq[n]$, we have $R(M_R)=R$ and
$P[R,R]-A=P[R,R]+I_{|R|}=S[R,R]$. The result follows from
Theorem~\ref{thm:general-projection-nullity} and
Corollary~\ref{cor:general-hull-variation}.
\end{proof}

\subsection{Bounds on the maximum hull dimension}
\label{subsec:max-hull-bounds}

The formulas in the preceding subsection express $h_{\max}(C)$
as a maximum over the norm assignments. A generator matrix in
standard form gives a lower bound from a chosen rescaling and an
upper bound that holds for all rescalings.

Let $C$ be an $[n,k]_{q^2}$ code. Since
$h_{\max}(C)=h_{\max}(C^{\perp_H})$, we may assume that
$1\leq k\leq n/2$. After a coordinate permutation, we may also
assume that $C$ has a generator matrix in standard form
$G=[I_k\mid A]$. Write $[k]=\{1,\ldots,k\}$ and
$[k]^c=[n]\setminus[k]$.

\begin{theorem}\label{thm:standard-form-hull-bounds}
Let $D$ and $E$ be nonsingular diagonal matrices over $\F_q$ of
orders $k$ and $n-k$, respectively. Then
\[
 k-\rank(D+AEA^\dagger)
 \leq h_{\max}(C)
 \leq \rank A.
\]
If $C$ is Hermitian LCD with projection matrix $P$, then
$\rank A=\rank P[[k],[k]^c]$.
\end{theorem}

\begin{proof}
Write $D=\operatorname{diag}(d_1,\ldots,d_k)$ and
$E=\operatorname{diag}(e_1,\ldots,e_{n-k})$. By surjectivity of
the norm map, there is a nonsingular diagonal matrix
$M=\operatorname{diag}(\lambda_1,\ldots,\lambda_n)$ with
\[
 \N(\lambda_i)=d_i \quad (1\leq i\leq k),\qquad
 \N(\lambda_{k+j})=e_j \quad (1\leq j\leq n-k).
\]
Then $MM^\dagger=\operatorname{diag}(D,E)$ and the Gram matrix
of $GM$ is $D+AEA^\dagger$. Equation~\eqref{eq:gram-hull} gives
the lower bound.

Every diagonal rescaling gives a Gram matrix of this form.
Since $D$ is nonsingular,
\[
 \rank(D+AEA^\dagger)
 \geq k-\rank(AEA^\dagger)
 \geq k-\rank A.
\]
This gives the upper bound. If $C$ is Hermitian LCD, then
\[
 P[[k],[k]^c]=(GG^\dagger)^{-1}A,
\]
which gives the rank identity.
\end{proof}

For chosen $D$ and $E$, the lower bound is obtained by computing the rank of a single $k\times k$ matrix, which is
$D+AEA^\dagger$.  
Over $\F_9$, taking $D=-I_k$ and $E=I_{n-k}$
changes the norms on the first $k$ coordinates to $-1$. If $C$ is Hermitian LCD and $S=I_n+P$, the resulting hull dimension is $\nullity(S[[k],[k]])$ by
Corollary~\ref{cor:F9-hull-variation}.

\begin{corollary}\label{cor:standard-form-upper-equality}
Let $r=\rank A$. Then $h_{\max}(C)=r$ if and only if there are
nonsingular diagonal matrices $D$ and $E$ as in
Theorem~\ref{thm:standard-form-hull-bounds} such that
the matrix $B:=AEA^\dagger$ satisfies
\[
 \rank B=r
 \qquad\text{and}\qquad
 BD^{-1}B=-B.
\]
In particular, if there exists a nonsingular diagonal matrix $E$ such that $AEA^\dagger$ is diagonal and $\rank(AEA^\dagger)=r$,
then $h_{\max}(C)=r$.
\end{corollary}

\begin{proof}
For fixed $D$ and $E$, let $X=-D^{-1}B$.
Since $D+B=D(I_k-X)$ and $D$ is nonsingular, we have
\[
k- \rank(D+B)= \nullity(D+B)=\nullity(I_k-X).
\]
If $u\in\ker(I_k-X)$, then $u=uX$, so $u$ is in
$\operatorname{row}(X)$. Therefore
\[
 \nullity(I_k-X)\leq\rank X=\rank B\leq r.
\]
So $\nullity(I_k-X)=r$ if and only if $\rank B=r$ and
$\ker(I_k-X)=\operatorname{row}(X)$. 
The latter equality holds if and only if every row of $X$ is fixed by right multiplication by $X$, that is, when $X^2=X$. Substituting
$X=-D^{-1}B$ gives the equivalent condition $BD^{-1}B=-B$.
Every admissible pair $D,E$ is realized by a diagonal rescaling,
so the equivalence follows.

Finally, assume that there exists a nonsingular diagonal matrix $E$ such that  $B$ is diagonal of rank $r$. Let $D_{ii}=-B_{ii}$
wherever $B_{ii}\ne0$ and choose nonzero entries elsewhere.
Then $D+B$ has exactly $k-r$ nonzero diagonal entries, so the
rescaled code has hull dimension $r$.
\end{proof}

The case $h_{\max}(C)=k$ corresponds to the existence of a
Hermitian self-orthogonal representative of $C$.

\begin{corollary}\label{cor:maximum-hull-self-orthogonal}
Let $C$ be an $[n,k]_{q^2}$ code with generator matrix
$G=[I_k\mid A]$. Then $C$ is monomially equivalent to a
Hermitian self-orthogonal code if and only if there exists
a nonsingular diagonal matrix $E$ over $\F_q$ such that
$AEA^\dagger$ is nonsingular and diagonal.
\end{corollary}

\begin{proof}
The code $C$ is monomially equivalent to a Hermitian
self-orthogonal code if and only if $h_{\max}(C)=k$.

Suppose that $h_{\max}(C)=k$. By
Theorem~\ref{thm:standard-form-hull-bounds}, we have $\rank A=k$.
Corollary~\ref{cor:standard-form-upper-equality} then gives
nonsingular diagonal matrices $D$ and $E$ over $\F_q$ such that
$B=AEA^\dagger$ has rank $k$ and satisfies $BD^{-1}B=-B$.
Since $B$ is nonsingular, this identity gives $B=-D$.

Conversely, if $AEA^\dagger$ is nonsingular and diagonal for some
nonsingular diagonal matrix $E$ over $\F_q$, then
$\rank(AEA^\dagger)=\rank A=k$. Then $h_{\max}(C)=k$ by
Corollary~\ref{cor:standard-form-upper-equality}.
\end{proof}

\begin{example}\label{ex:maximum-hull-one}
Let $p=\operatorname{char}(\F_q)$ and let $B$ be the code generated
by $G=[I_p\mid J_p]$, where $J_p$ is the $p\times p$ all-ones
matrix. Since $J_p^2=pJ_p=0$, we have $GG^\dagger=I_p$, so $B$
is Hermitian LCD. Theorem~\ref{thm:standard-form-hull-bounds}
gives $h_{\max}(B)\leq1$ because $\rank J_p=1$.

To attain the upper bound, take $D$ and $E$ as in
Theorem~\ref{thm:standard-form-hull-bounds}. Write
$J_p=\mathbf{1} \cdot\mathbf{1}^T$, and let $b=\sum_{i=1}^p E_{ii}$. Then
\[
 AEA^\dagger= J_p E J_p^\dagger
 = \mathbf{1}(\mathbf{1}^T E\mathbf{1})\mathbf{1}^T
 = bJ_p.
\]
Thus the rescaled Gram matrix is $D+bJ_p$. Letting
$a=\sum_{i=1}^p D_{ii}^{-1}$, we obtain
\[
 (D+bJ_p)D^{-1}\mathbf{1}=(1+ab)\mathbf{1}.
\]
Hence, choosing $D$ and $E$ with $ab=-1$ makes the Gram matrix singular and gives a
one-dimensional hull by the upper bound.

For $q\geq4$, choose $t\in\F_q\setminus\{0,1,-1\}$ and let
\[
 D=\operatorname{diag}\bigl((1+t)^{-1},1,\ldots,1\bigr),
 \qquad
 E=\operatorname{diag}\bigl(1-t^{-1},1,\ldots,1\bigr).
\]
Since $p=0$ in $\F_q$, these choices give $a=t$ and $b=-t^{-1}$.
For $q=3$, take $D=\operatorname{diag}(-1,-1,1)$ and
$E=\operatorname{diag}(-1,1,1)$, giving $a=-1$ and $b=1$.
In both cases $ab=-1$, so the Gram matrix is singular and
$h_{\max}(B)=1$.
\end{example}

\begin{example}
Let $k\geq3$ be such that $3 \mid k$ and let $C$ be generated over
$\F_9$ by $[I_k\mid A]$, where $A=I_k+J_k$ and $J_k$ is the
$k\times k$ all-ones matrix. Since $J_k^2=0$, we have
$AA^\dagger=I_k-J_k$. Taking $D=-I_k$ and $E=I_k$ in
Theorem~\ref{thm:standard-form-hull-bounds} gives
\[
 h_{\max}(C)\geq k-\rank(-J_k)=k-1.
\]
For this choice of $A$, the upper bound in
Theorem~\ref{thm:standard-form-hull-bounds} is $\rank A=k$,
so we use a different standard form to sharpen the bound.
Write $a_i=e_i+\mathbf{1}$ for the columns
of $A$. Swap the columns $e_1$ and $a_1$ of $[I_k\mid A]$ to
obtain $[U\mid V]$, where
\[
 U=[a_1\mid e_2\mid\cdots\mid e_k],
 \qquad
 V=[e_1\mid a_2\mid\cdots\mid a_k].
\]
Since $U$ is invertible, multiplying
by $U^{-1}$ gives the standard form $[I_k\mid A']$, where
$A'=U^{-1}V$. Since
\[
 \sum_{j=2}^k a_j=k\mathbf{1}-e_1=-e_1,
\]
the column $e_1$ is in the span of $a_2,\ldots,a_k$. These
$k-1$ columns are independent because $A$ is invertible, with
inverse $I_k-J_k$. Thus $\rank A'=\rank V=k-1$. By
Theorem~\ref{thm:standard-form-hull-bounds}, we have
$h_{\max}(C)\leq k-1$, so $h_{\max}(C)=k-1$.

More generally, if $[U\mid V]$ is a generator matrix of $C$ with
$U$ invertible, then the standard form $[I_k\mid U^{-1}V]$
gives $h_{\max}(C)\leq\rank V$.
\end{example}

\subsection{Bounds on the minimum number of rescaled coordinates}
\label{subsec:min-norm-changes}

For a fixed Hermitian LCD code $C$ and an attainable hull dimension
$h$, define
\[
 m_C(h)=\min\{|R(M)|:\dim\HullH(CM)=h\},
\]
where $M$ ranges over nonsingular diagonal matrices. Since setting
$\lambda_i=1$ whenever $\N(\lambda_i)=1$ does not change
$\dim\HullH(CM)$, the quantity $m_C(h)$ is also the minimum number of
coordinates that must be rescaled to attain hull dimension $h$. In this
subsection we consider bounding $m_C(h)$. We recall that
Equation~\eqref{eq:general-principal-nullity} in
Corollary~\ref{cor:general-hull-variation} gives $m_C(h)\geq h$.

\begin{corollary}\label{prop:zero-block-hull}
Let $C\leq\F_{q^2}^n$ be a nonzero Hermitian LCD code with projection
matrix $P$, and fix a nonempty set $R\subseteq[n]$.
\begin{enumerate}
\item[(i)] There exists a diagonal rescaling $M$ with $R(M)=R$ and
$\dim\HullH(CM)=|R|$ if and only if $P[R,R]$ is diagonal and
$P_{ii}\notin\{0,1\}$ for every $i\in R$.

\item[(ii)] For every such $M=\operatorname{diag}(\lambda_1,\ldots,\lambda_n)$,
the norms on $R$ are uniquely determined by
\[
 \N(\lambda_i)=1-P_{ii}^{-1},\qquad i\in R.
\]
\end{enumerate}
\end{corollary}

\begin{proof}
For a diagonal rescaling $M$ with $R(M)=R$, let
$A=\operatorname{diag}\bigl((1-\N(\lambda_i))^{-1}\bigr)_{i\in R}$
as in Theorem~\ref{thm:general-projection-nullity}.
Then $\dim\HullH(CM)$ is the nullity of $P[R,R]-A$.
Since $P[R,R]-A$ has order $|R|$, its nullity equals $|R|$ if and only if
$
 A=P[R,R].
$
As $M$ varies with $R(M)=R$, the entries of $A$ range independently over
$\F_q\setminus\{0,1\}$. This proves~\textup{(i)}.

For any $M$ attaining equality, comparing the $i$-th diagonal entry
of $A=P[R,R]$ gives $(1-\N(\lambda_i))^{-1}=P_{ii}$, which
proves~\textup{(ii)}.
\end{proof}

\begin{remark}\label{rem:min-changes}
Starting from a fixed LCD representative, an attainable hull dimension
$h$ may require more than $h$ changes. For example, let
$C_0=\langle(1,1,1,1)\rangle$ over $\F_9$. After $r$ changes, its
Gram matrix has the single entry $(4-r)-r=4-2r$ in $\F_3$.
This entry is nonzero for $r=0,1$ and zero for $r=2$. Thus
$h_{\max}(C_0)=1$, but reaching hull dimension $1$ from $C_0$
requires two changes.
\end{remark}

Corollary~\ref{prop:zero-block-hull} characterizes when the lower
bound $m_C(h)\geq h$ is attained. The following proposition shows
that, even for fixed $q>2$, any upper bound on $m_C(h)$ that is
uniform over all Hermitian LCD codes must grow at least
quadratically in $h$. 

\begin{proposition}\label{ex:quadratic-norm-changes}
For every prime power $q>2$ and every $h\geq1$, there exists a
Hermitian LCD $[2h^2,h]_{q^2}$ code $C$ with $m_C(h)=h^2$.
\end{proposition}

\begin{proof}
Let $e_1,\ldots,e_h$ be the standard basis column vectors of
$\F_{q^2}^h$, and choose $\omega\in\F_{q^2}\setminus\F_q$.
Enumerate the following vectors as $u_1,\ldots,u_{h^2}$:
\[
 e_i \quad (1\leq i\leq h),\qquad
 e_i+e_j,\quad e_i+\omega e_j \quad (1\leq i<j\leq h).
\]
The matrices $u_su_s^\dagger$ form an $\F_q$-basis of the space of Hermitian $h\times h$ matrices, see~\cite[p. 611]{orel2007}.

Let $U=[u_1\mid\cdots\mid u_{h^2}]$. Its columns include
$e_1,\ldots,e_h$, so $U$ has rank $h$. By
\cite[Corollary~5.8]{carlet2018b}, there is a nonsingular diagonal
matrix $L=\operatorname{diag}(\rho_1,\ldots,\rho_{h^2})$ such that
$UL$ generates a Hermitian LCD code. Setting
$\gamma_s=\N(\rho_s)\in\F_q^*$, we obtain the nonsingular Gram matrix
\[
 (UL)(UL)^\dagger
 =\sum_{s=1}^{h^2}\gamma_s u_su_s^\dagger.
\]

Since $q>2$, write each $\gamma_s=a_s+b_s$ with
$a_s,b_s\in\F_q^*$. Choose $\alpha_s,\beta_s\in\F_{q^2}^*$ with
$\N(\alpha_s)=a_s$ and $\N(\beta_s)=b_s$, and set
\[
 G=[\alpha_1u_1\mid\beta_1u_1\mid\cdots\mid
      \alpha_{h^2}u_{h^2}\mid\beta_{h^2}u_{h^2}].
\]
Then
\[
 GG^\dagger
 =\sum_{s=1}^{h^2}(a_s+b_s)u_su_s^\dagger
 =\sum_{s=1}^{h^2}\gamma_s u_su_s^\dagger.
\]
Thus $G$ generates a Hermitian LCD $[2h^2,h]_{q^2}$ code $C$ of dimension $h$.

Since $\dim C=h$, a rescaling attains hull dimension $h$ only if its Gram matrix is zero. 
This occurs if and only if the coefficient
of each $u_su_s^\dagger$ is zero. If both rescaling factors
in the $s$-th pair have norm one, the coefficient remains
$\gamma_s\ne0$. Thus at least one norm must change in each pair,
giving $m_C(h)\geq h^2$.

Conversely, choose $\lambda_s\in\F_{q^2}^*$ with
$\N(\lambda_s)=-a_s/b_s$ and let
$
 M=\operatorname{diag}(1,\lambda_1,\ldots,1,\lambda_{h^2}).
$
Then the coefficient of each $u_su_s^\dagger$ in $(GM)(GM)^\dagger$
is $a_s+b_s\N(\lambda_s)=0$. This rescaling attains hull dimension
$h$ with one norm change per pair, so $m_C(h)=h^2$.
\end{proof}

The next proposition gives families that require exactly $2h$ norm
changes for $q\geq4$ and exactly $3h$ for $q=3$.
In Section~\ref{sec:hermitian}, we establish the upper bounds
$m_C(1)\leq2$ for $q\geq4$ and $m_C(1)\leq3$ for $q=3$ whenever
hull dimension one is attainable. 

\begin{proposition}\label{prop:sharp-cost-hull-h}
For every prime power $q>2$ and every $h\geq1$, there exists a Hermitian LCD code $C$ over $\F_{q^2}$ with
\[
 m_C(h)=
 \begin{cases}
  2h, & q\geq4,\\
  3h, & q=3.
 \end{cases}
\]
\end{proposition}

\begin{proof}
Let $p=\operatorname{char}(\F_q)$ and let $B$ be the code generated
by $G=[I_p\mid J_p]$ in Example~\ref{ex:maximum-hull-one}.
Since $GG^\dagger=I_p$, its projection matrix is
\[
 P=G^\dagger G=
 \begin{pmatrix}
  I_p & J_p\\
  J_p & 0
 \end{pmatrix}.
\]
All diagonal entries of $P$ belong to $\{0,1\}$, so
Corollary~\ref{prop:zero-block-hull} rules out a one-dimensional
hull after a single norm change. For $q=3$, we also have
\[
 I_6+P=
 \begin{pmatrix}
  -I_3 & J_3\\
  J_3  & I_3
 \end{pmatrix}.
\]
Every principal submatrix of order two has determinant $1$ in
$\F_3$. Thus Corollary~\ref{cor:F9-hull-variation} rules out
a one-dimensional hull after two norm changes.
Using the rescalings $D$ and $E$ in Example~\ref{ex:maximum-hull-one}, we have $m_B(1)=2$ for $q\geq4$ and
$m_B(1)=3$ for $q=3$.
Let 
\begin{equation*}
 C=\underbrace{B\oplus B\oplus\cdots\oplus B}_{h\text{ copies}}.
\end{equation*}
Since $h_{\max}(B)=1$ by Example~\ref{ex:maximum-hull-one}, a
rescaled copy of $C$ has hull dimension $h$ only if each of its
$h$ rescaled copies of $B$ has a one-dimensional hull.
Applying the rescaling above to
each block $B$, we have $m_C(h)=h\,m_B(1)$.
\end{proof}

\section{Rigid Hermitian LCD codes}
\label{sec:hermitian}

When $q=2$, every element of $\F_4^*$ has norm $1$, so the Hermitian
hull dimension is invariant under monomial equivalence and every
Hermitian LCD code over $\F_4$ is rigid. For $q>2$, we now apply the
framework of Section~\ref{sec:hull-variation} to obtain the following
classification.

\begin{theorem}\label{thm:strict-hermitian}
Let $q>2$ and let $C$ be an $[n,k]_{q^2}$ code. Then $C$ is
rigid Hermitian LCD if and only if $C$ is a coordinate
subspace. Moreover, if $C$ is Hermitian LCD and is not a
coordinate subspace, then there exists a nonsingular diagonal matrix
$M$ over $\F_{q^2}$ such that $\dim\HullH(CM)=1$ with
\begin{enumerate}
\item[(i)] $|R(M)|\leq2$ if $q\geq4$,
\item[(ii)] $|R(M)|\leq3$ if $q=3$.
\end{enumerate}
\end{theorem}

An immediate consequence we obtain is the following. 

\begin{corollary}\label{cor:all-hermitian}
Let $q>2$ and let $C\leq\F_{q^2}^n$.
There exists a code monomially equivalent to $C$ with
Hermitian hull dimension one if and only if $C$ is not a
coordinate subspace.
\end{corollary}

Every coordinate subspace, including $\{0\}$ and $\F_{q^2}^n$, is rigid
Hermitian LCD, and any rigid Hermitian LCD code is necessarily Hermitian
LCD. Moreover, for a Hermitian LCD $[n,k]_{q^2}$ code $C$ with
$1\leq k<n$, its dual $C^{\perp_H}$ is a coordinate subspace if and only
if $C$ is, and by~\eqref{eq:dual-hull} we have
$\HullH(CM)=\HullH\bigl(C^{\perp_H}(M^{\dagger})^{-1}\bigr)$ with
$R\bigl((M^{\dagger})^{-1}\bigr)=R(M)$ for every nonsingular diagonal
matrix $M$. Hence, to prove Theorem~\ref{thm:strict-hermitian}, we may
assume without loss of generality that $C$ is a Hermitian LCD
$[n,k]_{q^2}$ code with $1\leq k\leq n/2$.

We consider the cases $q\geq4$ and $q=3$ in Theorems~\ref{thm:qge4}
and~\ref{thm:q3}, respectively. 

\begin{theorem}\label{thm:qge4}
Let $q\geq4$ and let $C$ be a Hermitian LCD $[n,k]_{q^2}$ code with
$1\leq k\leq n/2$. Then $C$ is rigid Hermitian LCD if and only if $C$
is a coordinate subspace. Moreover, if $C$ is not a coordinate
subspace, there exists a nonsingular diagonal matrix $M$ over
$\F_{q^2}$ with $|R(M)|\leq2$ such that $\dim\HullH(CM)=1$.
\end{theorem}

\begin{proof}
A coordinate subspace is rigid Hermitian LCD. Suppose conversely
that $C$ is not a coordinate subspace, and let $P$ be the projection
matrix of $C$. By Lemma~\ref{lem:projector-coordinate}, $P$ is not
diagonal.

If $P_{ii}\notin\{0,1\}$ for some $i\in[n]$, then $P[\{i\},\{i\}]$ is
diagonal, so Corollary~\ref{prop:zero-block-hull}\textup{(i)} applied
to $R=\{i\}$ gives a diagonal rescaling $M$ with $R(M)=\{i\}$ and
$\dim\HullH(CM)=1$.

Assume now that $P_{ii}\in\{0,1\}$ for every $i\in[n]$. Since $P$ is
not diagonal, choose $1\leq i<j\leq n$ with $P_{ij}\ne0$, and set
$R=\{i,j\}$ and $\rho=\N(P_{ij})\in\F_q^*$. For
$a_i,a_j\in\F_q\setminus\{0,1\}$, the matrix
\[
 P[R,R]-\operatorname{diag}(a_i,a_j)
 =\begin{pmatrix}P_{ii}-a_i&P_{ij}\\ P_{ji}&P_{jj}-a_j\end{pmatrix}
\]
has determinant $(P_{ii}-a_i)(P_{jj}-a_j)-\rho$. Since
$P_{ii},P_{jj}\in\{0,1\}$, as $a_i$ and $a_j$ run through
$\F_q\setminus\{0,1\}$, the elements $P_{ii}-a_i$ and $P_{jj}-a_j$
run through subsets $X,Y\subseteq\F_q^*$ of cardinality $q-2$. Since
$\rho X^{-1}=\{\rho x^{-1}:x\in X\}\subseteq\F_q^*$ also has
cardinality $q-2$ and $|\F_q^*|=q-1$, we have
\[
 |\rho X^{-1}\cap Y|\geq(q-2)+(q-2)-(q-1)=q-3\geq1.
\]
Choosing $a_i,a_j\in\F_q\setminus\{0,1\}$ with
$P_{jj}-a_j=\rho(P_{ii}-a_i)^{-1}$ makes
$P[R,R]-\operatorname{diag}(a_i,a_j)$ singular of rank one (as
$P_{ij}\ne0$), hence of nullity one. Choosing $\lambda_t\in\F_{q^2}^*$
of norm $1-a_t^{-1}$ for $t\in R$ and setting $\lambda_t=1$ for
$t\notin R$ gives a diagonal matrix $M$ with $R(M)=R$ and
$\dim\HullH(CM)=1$ by~\eqref{eq:general-principal-nullity}. In both
cases, $C$ is not rigid Hermitian LCD.
\end{proof}
 
We next consider the case $q=3$.

\begin{lemma}\label{lem:involution}
Let $S\in\F_9^{n\times n}$ satisfy $S^{\dagger}=S$ and $S^2=I_n$.
If every principal submatrix of $S$ of order at most three is
nonsingular, then $S$ is diagonal.
\end{lemma}

\begin{proof}
Assume that every principal submatrix of $S$ of order at most three
is nonsingular, and suppose for a contradiction that $S$ is not
diagonal.

1. We first record some observations on principal submatrices of
order one and two. For convenience, write $\varepsilon_i=S_{ii}$.
Since $S^{\dagger}=S$, each $\varepsilon_i$ belongs to $\F_3$, and
since the principal submatrix $S[\{i\},\{i\}]=(\varepsilon_i)$ is
nonsingular, we have $\varepsilon_i\in\{1,-1\}$.

For every pair $i\ne j$ with $S_{ij}\ne0$, the principal submatrix
of order two $S[\{i,j\},\{i,j\}]$ has
\[
 \det S[\{i,j\},\{i,j\}]
 =\det\begin{pmatrix}\varepsilon_i&S_{ij}\\ S_{ji}&\varepsilon_j\end{pmatrix}
 =\varepsilon_i\varepsilon_j-\N(S_{ij}),
\]
which is nonzero by assumption. Here
$\varepsilon_i\varepsilon_j\in\{1,-1\}$, and since $S_{ij}\ne0$, we
also have $\N(S_{ij})\in\F_3^*=\{1,-1\}$. Then
\begin{equation}\label{eq:edge-norm}
 \N(S_{ij})=-\varepsilon_i\varepsilon_j
\end{equation}
whenever $i\ne j$ and $S_{ij}\ne0$.

2. Let $\Tr(z)=z+z^3$. Since $S^{\dagger}=S$, for distinct $i,j,k$
we have $(S_{ij}S_{jk}S_{ki})^3=S_{ik}S_{kj}S_{ji}$, so for
$T=\{i,j,k\}$,
\begin{equation}\label{eq:order-three-det}
 \det S[T,T]
 =\varepsilon_i\varepsilon_j\varepsilon_k
 -\varepsilon_i\N(S_{jk})-\varepsilon_j\N(S_{ik})-\varepsilon_k\N(S_{ij})
 +\Tr(S_{ik}S_{kj}S_{ji}).
\end{equation}
Since $S$ is not diagonal, fix $i\ne j$ with $S_{ij}\ne0$. We claim
that, if $k\notin\{i,j\}$, then
\begin{equation}\label{eq:triangle-trace}
 \Tr(S_{ik}S_{kj}S_{ji})=-\varepsilon_j\N(S_{ik}).
\end{equation}
If $S_{ik}=S_{jk}=0$, both sides are zero. Suppose that exactly one
of $S_{ik},S_{jk}$ is nonzero, say $S_{ik}\ne0$ and $S_{jk}=0$ (the
case $S_{ik}=0$ and $S_{jk}\ne0$ is analogous). Then
by~\eqref{eq:edge-norm} and~\eqref{eq:order-three-det}, we have
\[
 \det S[T,T]
 =\varepsilon_i\varepsilon_j\varepsilon_k
 -\varepsilon_j(-\varepsilon_i\varepsilon_k)
 -\varepsilon_k(-\varepsilon_i\varepsilon_j)
 =3\varepsilon_i\varepsilon_j\varepsilon_k=0,
\]
a contradiction. Finally, suppose that both $S_{ik}$ and $S_{jk}$
are nonzero, and let $z:=S_{ik}S_{kj}S_{ji}$. By~\eqref{eq:edge-norm},
we have
\[
 \N(z)=\N(S_{ik})\N(S_{kj})\N(S_{ji})
 =(-\varepsilon_i\varepsilon_k)(-\varepsilon_k\varepsilon_j)
 (-\varepsilon_j\varepsilon_i)=-1.
\]
Since $\N(z)=z^4$ in $\F_9$, we have $z^4=-1$ and hence
$z^6=z^2z^4=-z^2$. Therefore
\[
 \Tr(z)^2=(z+z^3)^2=z^2+2z^4+z^6=z^2-2-z^2=-2=1.
\]
This gives $\Tr(z)=\pm1$. Also from~\eqref{eq:edge-norm}, we have
\[
 -\varepsilon_i\N(S_{jk})
 =-\varepsilon_j\N(S_{ik})
 =-\varepsilon_k\N(S_{ij})
 =\varepsilon_i\varepsilon_j\varepsilon_k.
\]
Hence~\eqref{eq:order-three-det} becomes
\[
 \det S[T,T]
 =\varepsilon_i\varepsilon_j\varepsilon_k
 +3\,\varepsilon_i\varepsilon_j\varepsilon_k+\Tr(z)
 =\varepsilon_i\varepsilon_j\varepsilon_k+\Tr(z).
\]
Since $\det S[T,T]\ne0$ by assumption, it follows that
$\Tr(z)\ne-\varepsilon_i\varepsilon_j\varepsilon_k$. Hence
\[
 \Tr(z)=\varepsilon_i\varepsilon_j\varepsilon_k
 =-\varepsilon_j\N(S_{ik}),
\]
where the last equality is~\eqref{eq:edge-norm} for the pair
$\{i,k\}$. This proves~\eqref{eq:triangle-trace} in this case.

3. The $(i,i)$ entry of $S^2=I_n$ is
\[
 \N(S_{i1})+\N(S_{i2})+\cdots+\N(S_{in})
 =\varepsilon_i^2+\N(S_{ij})+\sum_{k\ne i,j}\N(S_{ik})=1.
\]
Since $\varepsilon_i^2=1$, we have
\begin{equation}\label{eq:row-norm}
 \sum_{k\ne i,j}\N(S_{ik})=-\N(S_{ij}).
\end{equation}
Since $i\ne j$, the $(i,j)$ entry of $S^2=I_n$ is
\[
 S_{i1}S_{1j}+\cdots+S_{in}S_{nj}
 =(\varepsilon_i+\varepsilon_j)S_{ij}+\sum_{k\ne i,j}S_{ik}S_{kj}=0.
\]
Multiplying by $S_{ji}$ and using $S_{ij}S_{ji}=\N(S_{ij})$, we
obtain
\begin{equation}\label{eq:row-orthogonality}
 (\varepsilon_i+\varepsilon_j)\N(S_{ij})
 +\sum_{k\ne i,j}S_{ik}S_{kj}S_{ji}=0.
\end{equation}
The first term $(\varepsilon_i+\varepsilon_j)\N(S_{ij})$ lies in
$\F_3$, where $\Tr(c)=2c=-c$. Taking the trace in
Equation~\eqref{eq:row-orthogonality} and
using~\eqref{eq:triangle-trace}, we get
\[
 -(\varepsilon_i+\varepsilon_j)\N(S_{ij})
 -\varepsilon_j\sum_{k\ne i,j}\N(S_{ik})=0.
\]
Substituting~\eqref{eq:row-norm} gives
\[
 0=-(\varepsilon_i+\varepsilon_j)\N(S_{ij})+\varepsilon_j\N(S_{ij})
  =-\varepsilon_i\N(S_{ij}).
\]
This is a contradiction, since $\varepsilon_i\ne0$ and
$\N(S_{ij})\ne0$. Hence $S$ is diagonal.
\end{proof}

\begin{theorem}\label{thm:q3}
Let $q=3$ and let $C$ be a Hermitian LCD $[n,k]_9$ code with
$1\leq k\leq n/2$. Then $C$ is rigid Hermitian LCD if and only if $C$
is a coordinate subspace. Moreover, if $C$ is not a coordinate
subspace, there exists a nonempty subset $R\subseteq[n]$ with
$|R|\leq3$ such that $\dim\HullH(CM_R)=1$.
\end{theorem}

\begin{proof}
A coordinate subspace is rigid Hermitian LCD. 
Conversely, suppose that $C$ is not a coordinate subspace.
Let $P$ be the projection matrix of $C$ and $S=I_n+P$. Since $P^{\dagger}=P$ and $P^2=P$, we have $S^{\dagger}=S$ and $S^2=I_n$. 
By Lemma~\ref{lem:projector-coordinate}, $P$ is not diagonal, and hence
$S$ is not diagonal. By Lemma~\ref{lem:involution}, $S$ has a
singular principal submatrix of order at most three. 
Let $R\subseteq[n]$ be nonempty with minimum size such that $S[R,R]$ is singular. Then $|R|\leq3$. 
If $|R|=1$, then $S[R,R]$ is zero with
nullity one.  
If $|R|\in\{2,3\}$, then every $(|R|-1)\times(|R|-1)$
principal submatrix of $S[R,R]$ is nonsingular by minimality, so $\rank S[R,R]=|R|-1$ and again $\nullity\bigl(S[R,R]\bigr)=1$.
Applying Corollary~\ref{cor:F9-hull-variation} with $C_0=C$ gives $\dim\HullH(CM_R)=1$, so $C$ is not rigid Hermitian LCD.
\end{proof}
 
\begin{remark}
Both bounds in Theorem~\ref{thm:strict-hermitian} are sharp by Proposition~\ref{prop:sharp-cost-hull-h} with $h=1$.
\end{remark}

Theorems~\ref{thm:qge4} and~\ref{thm:q3} yield
Algorithm~\ref{alg:hermitian-hull-one}, which finds a diagonal rescaling
with the minimum number of norm changes needed to obtain a
one-dimensional Hermitian hull, whenever such a rescaling exists.

\begin{algorithm}[!p]
\caption{Minimum-norm-change construction of a one-dimensional Hermitian hull}
\label{alg:hermitian-hull-one}
\begin{algorithmic}[1]
\Statex \textbf{Input.} A generator matrix $G$ of a Hermitian LCD code
$C\leq\F_{q^2}^n$, with $q>2$.
\Statex \textbf{Output.} A diagonal matrix $M$ such that $\dim\HullH(CM)=1$ with the minimum number of
norm changes, or a report that no such
rescaling exists.
\Statex
\Statex \textbf{Step 1. Compute the projection matrix.}
\State $P\gets G^\dagger(GG^\dagger)^{-1}G$.
\If{$P$ is diagonal}
    \State \Return ``No such rescaling exists.''
\EndIf
\Statex
\Statex \textbf{Step 2. Select the coordinates and diagonal shifts $a_i$.}
\If{there is an $i$ with $P_{ii}\notin\{0,1\}$}
    \State Set $R\gets\{i\}$ and $a_i\gets P_{ii}$.
\ElsIf{$q\geq4$}
    \State Choose $i<j$ with $P_{ij}\ne0$ and set $R\gets\{i,j\}$.
    \State Set $\alpha\gets P_{ii}$, $\beta\gets P_{jj}$,
    and $\rho\gets\N(P_{ij})$.
    \State Choose $x\in\F_q^*$ such that
    $\alpha-x,\ \beta-\rho/x\in\F_q\setminus\{0,1\}$.
    \State Set $a_i\gets\alpha-x$ and $a_j\gets\beta-\rho/x$.
\Else
    \State Set $S\gets I_n+P$.
    \If{$S$ has a singular principal submatrix of order two}
        \State Let $R$ be the index set of such a submatrix.
    \Else
        \State Fix $i<j$ with $S_{ij}\ne0$.
        \State Test the triples $\{i,j,\ell\}$ for $\ell\notin\{i,j\}$
        and let $R$ index a singular principal submatrix.
    \EndIf
    \State Set $a_i\gets-1$ for every $i\in R$.
\EndIf
\Statex
\Statex \textbf{Step 3. Construct the rescaling.}
\State For each $i\in R$, choose $\lambda_i\in\F_{q^2}^*$ with
$\N(\lambda_i)=1-a_i^{-1}$.
\State Set $\lambda_i\gets1$ for $i\notin R$.
\State \Return $M=\operatorname{diag}(\lambda_1,\ldots,\lambda_n)$.
\end{algorithmic}
\end{algorithm}

\section{Euclidean hull variation and rigid LCD codes in even characteristic}
\label{sec:euclidean}

Throughout this section, let $q=2^m$ with $m\geq2$. Since $q>3$, every linear code $C\leq\F_q^n$ admits a Euclidean LCD representative.
Following \cite{chen2023}, we write $h_{\max}^E(C)$ for the maximum Euclidean hull dimension among codes monomially equivalent to $C$.
Coordinate permutations preserve the Euclidean hull dimension, and $(CM)^{\perp_E}=C^{\perp_E}M^{-1}$ for every nonsingular diagonal matrix $M$, so $\HullE(CM)=\HullE(C^{\perp_E}M^{-1})$. Hence it is
sufficient to consider diagonal rescalings $CM$, and we have
$h_{\max}^E(C)=h_{\max}^E(C^{\perp_E})$.

In characteristic two, the squaring map
$\lambda\mapsto\lambda^2$ is a bijection on $\F_q^*$. For a
nonsingular diagonal matrix $M=\operatorname{diag}(\lambda_1,\ldots,\lambda_n)$
over $\F_q$, rescaling coordinate $i$ multiplies its contribution to the Gram matrix $GG^T$ by $\lambda_i^2$, and $\lambda_i^2\ne1$ if and
only if $\lambda_i\ne1$. Thus only the rescaled coordinates
\[
 R=\{i\in[n]:\lambda_i\ne1\}
\]
change the Gram matrix. 
Also, if $R=\varnothing$, then $M=I_n$. 
Consequently, the projection formula in Theorem~\ref{thm:general-projection-nullity} carries over with transpose in place of $\dagger$.

\begin{theorem}\label{thm:euclidean-hull-variation}
Let $C\leq\F_q^n$ be a nonzero Euclidean LCD code with projection
matrix $P$. Let $M=\operatorname{diag}(\lambda_1,\ldots,\lambda_n)$ be
a nonsingular diagonal matrix over $\F_q$ with
$R=\{i\in[n]:\lambda_i\ne1\}\ne\varnothing$, and let
\[
 A=\operatorname{diag}\bigl((\lambda_i^2+1)^{-1}\bigr)_{i\in R}.
\]
Then the map
\[
 \Psi_E\colon \ker\bigl(P[R,R]+A\bigr)\longrightarrow\HullE(CM),
 \qquad u\longmapsto uP[R,[n]]M,
\]
is a linear isomorphism.
\end{theorem} 

\begin{corollary}\label{cor:euclidean-hull-variation}
Let $C$ be an $[n,k]_q$ code with $1\leq k\leq n/2$. Fix a Euclidean
LCD representative $C_0$ with projection matrix $P$. For every
nonsingular diagonal matrix $M=\operatorname{diag}(\lambda_1,\ldots,\lambda_n)$
over $\F_q$ with $R=\{i\in[n]:\lambda_i\ne1\}\ne\varnothing$ and $A$
as in Theorem~\ref{thm:euclidean-hull-variation}, we have
\begin{equation}\label{eq:euclidean-principal-nullity}
 \dim\HullE(C_0M)=\nullity\bigl(P[R,R]+A\bigr)\leq |R|.
\end{equation}
Moreover,
\begin{equation}\label{eq:euclidean-max-principal}
 h_{\max}^E(C)
 =\max_{\substack{\varnothing\ne R\subseteq[n-1]\\
                  a_i\in\F_q\setminus\{0,1\},\ i\in R}}
  \nullity\bigl(P[R,R]+\operatorname{diag}(a_i)_{i\in R}\bigr).
\end{equation}
\end{corollary} 

\begin{corollary}\label{cor:euclidean-zero-block}
Let $C\leq\F_q^n$ be a nonzero Euclidean LCD code with projection
matrix $P$, and fix a nonempty set $R\subseteq[n]$.
\begin{enumerate}
\item[(i)] There exists a nonsingular diagonal matrix
$M=\operatorname{diag}(\lambda_1,\ldots,\lambda_n)$ over $\F_q$ with
$\{i\in[n]:\lambda_i\ne1\}=R$ and $\dim\HullE(CM)=|R|$ if and only if
$P[R,R]$ is diagonal and $P_{ii}\notin\{0,1\}$ for every $i\in R$.

\item[(ii)] For such $M$, the entries on $R$ are uniquely determined
by $\lambda_i^2=1+P_{ii}^{-1}$ for $i\in R$.
\end{enumerate}
\end{corollary} 

We also obtain a classification of rigid Euclidean LCD codes in even characteristic by
the same argument as in Theorem~\ref{thm:qge4}.

\begin{theorem}\label{cor:euclidean}
Let $q=2^m$ with $m\geq2$, and let $C\leq\F_q^n$. Then $C$ is rigid
Euclidean LCD if and only if $C$ is a coordinate subspace. Moreover,
if $C$ is Euclidean LCD and is not a coordinate subspace, then there exists
a nonsingular diagonal matrix
$M=\operatorname{diag}(\lambda_1,\ldots,\lambda_n)$ over $\F_q$ with
$|\{i\in[n]:\lambda_i\ne1\}|\leq2$ such that $\dim\HullE(CM)=1$.
\end{theorem}

\begin{corollary}\label{cor:all-euclidean}
Let $q=2^m$ with $m\geq2$, and let $C\leq\F_q^n$. There exists a code
monomially equivalent to $C$ with Euclidean hull dimension one if and
only if $C$ is not a coordinate subspace.
\end{corollary} 

We conclude this section with a few remarks comparing Theorem~\ref{cor:euclidean} with
previous sufficient conditions for obtaining a one-dimensional
Euclidean hull from an LCD code. We first record a criterion for Euclidean LCD codes.

\begin{lemma}\label{lem:lcd-hyperplane}
Let $C\leq\F_q^n$ be a Euclidean LCD code and let $r$ be a nonzero
codeword of $C$. Let $C'=\{c\in C:cr^T=0\}$. Then $C'$ is Euclidean
LCD if and only if $rr^T\ne0$.
\end{lemma}

\begin{proof}
If $rr^T=0$, then $r\in C'$ is nonzero and orthogonal to $C'$, so $C'$
is not LCD. Conversely, if $rr^T\ne0$, then $c\mapsto cr^T$ is a
nonzero linear functional on $C$ with kernel $C'$ and $r\notin C'$, so
$C=C'+\langle r\rangle$. Any $x\in C'$ orthogonal to $C'$ is also
orthogonal to $r$, hence to $C$, forcing $x=0$ since $C$ is LCD.
\end{proof}

\begin{remark}\label{rem:chen}
We show that \cite[Theorem~4.1]{chen2023} is a special case of
Theorem~\ref{cor:euclidean}. For $q\geq4$ even, Chen shows that a
Euclidean LCD code $C$ with $d(C)\geq2$ and $d(C^{\perp_E})\geq2$ can
be rescaled at coordinate $i$ to obtain hull dimension one whenever
the shortenings $S_i(C)$ and $S_i(C^{\perp_E})$ at coordinate $i$ are
both LCD. Let $r_i=e_iP\in C$ and $r_i'=e_i+r_i\in C^{\perp_E}$. Then
$c_i=cr_i^T$ for $c\in C$ and $c_i=c(r_i')^T$ for $c\in C^{\perp_E}$,
with $r_i\ne0$ as $d(C^{\perp_E})\geq2$ and $r_i'\ne0$ as
$d(C)\geq2$. Since $r_ir_i^T=P_{ii}$ and $r_i'(r_i')^T=1+P_{ii}$,
Lemma~\ref{lem:lcd-hyperplane} gives
\[
 S_i(C)\text{ is LCD}\ \Longleftrightarrow\ P_{ii}\ne0,
 \qquad
 S_i(C^{\perp_E})\text{ is LCD}\ \Longleftrightarrow\ P_{ii}\ne1.
\]
Thus $P_{ii}\notin\{0,1\}$, and Corollary~\ref{cor:euclidean-zero-block}
with $R=\{i\}$ and $\lambda_i^2=1+P_{ii}^{-1}$ yields
$\dim\HullE(CM)=1$, recovering \cite[Theorem~4.1]{chen2023}.
\end{remark}

\begin{remark}\label{rem:bdm} The results in 
\cite[Theorem~3.3 and Corollary~4.5]{bhowmick2026} are also special cases
of Theorem~\ref{cor:euclidean}. For $q\geq4$ even,
\cite[Theorem~3.3]{bhowmick2026} considers a Euclidean LCD code $C$ with
generator matrix
\[
 G=\begin{pmatrix}1&0&v\\0&I_{k-1}&B\end{pmatrix},
 \qquad vv^T\ne0,\qquad vB^T=0.
\]
Since $vB^T=0$, the Gram matrix $\Omega=GG^T$ is block diagonal with top-left entry   $1+vv^T\ne0$. 
As the first column of $G$ is $e_1^T$, we have
$P_{11}=(\Omega^{-1})_{11}=(1+vv^T)^{-1}\notin\{0,1\}$, so
Corollary~\ref{cor:euclidean-zero-block} with $R=\{1\}$ and
$\lambda_1^2=1+P_{11}^{-1}=vv^T$ recovers
\cite[Theorem~3.3]{bhowmick2026}.

Similarly, \cite[Corollary~4.5]{bhowmick2026} considers a Euclidean LCD
code $C$ with generator matrix
\[
 G=\begin{pmatrix}\alpha&0&P_1\\0&I_{k-1}&P_2\end{pmatrix},
 \qquad \alpha\ne0,
\]
and assumes $\beta:=\det(\Omega)+\alpha^2\det(I_{k-1}+P_2P_2^T)\ne0$,
where $\Omega=GG^T$. 
Since the first column of $G$ is
$g_1=(\alpha,0,\ldots,0)^T$, Cramer's rule gives
\[
 P_{11}=g_1^T\Omega^{-1}g_1=\alpha^2(\Omega^{-1})_{11}
 =\frac{\alpha^2\det(I_{k-1}+P_2P_2^T)}{\det(\Omega)},
\]
so $\beta=\det(\Omega)(1+P_{11})$ and $\beta\ne0$ means $P_{11}\ne1$.
Since $\alpha\ne0$, $C$ contains a codeword with nonzero first coordinate. 
If $C$ is a coordinate subspace, then $e_1\in C$ and
$P_{11}=e_1Pe_1^T=1$, a contradiction. 
Thus $C$ is not a coordinate
subspace, and Theorem~\ref{cor:euclidean} recovers
\cite[Corollary~4.5]{bhowmick2026}.
\end{remark}

\begin{remark}
When $q\in\{2,3\}$, every $\lambda\in\F_q^*$ satisfies $\lambda^2=1$,
so the Euclidean hull dimension is invariant under monomial
equivalence and every Euclidean LCD code over $\F_2$ or $\F_3$ is
rigid. Together with Theorem~\ref{cor:euclidean}, this classifies
rigid Euclidean LCD codes for all $q=2^m$ ($m\geq1$) and for $q=3$.
For odd prime powers $q\geq5$, rigid Euclidean LCD codes need not be
coordinate subspaces. In~\cite[Theorem~4.9]{maouche2023}, Maouche
proved that when $q\equiv3\pmod4$, the code generated by $[I_k\mid I_k]$
is rigid Euclidean LCD. Classifying rigid Euclidean LCD codes for odd
$q\geq5$ remains open.
\end{remark}

\section{Application to qutrit quantum codes}
\label{sec:qutrit}

In this section, we consider applications of the classification of rigid Hermitian LCD codes in constructing qutrit entanglement-assisted quantum error-correcting codes (EAQECCs). 
We note that EAQECCs generalize quantum stabilizer codes, as shown by Brun et al.~\cite{brun2006}. 
The use of entanglement in the design of quantum
error-correcting codes can boost their communication rates and error-control capabilities. We recall that an $[[n,\kappa,\delta;c]]_q$ EAQECC encodes $\kappa$ logical qudits into $n$ physical qudits with minimum distance $\delta$ using $c$ pre-shared maximally entangled pairs.

Let $C$ be an $[n,k,d]_9$ code with $k\geq1$, and let
$h=\dim\HullH(C)$. Applying the Hermitian construction in
\cite[Proposition~1]{luo2024} to $C^{\perp_H}$ gives a qutrit
EAQECC with parameters
\begin{equation}\label{eq:qutrit-hull-construction}
\begin{gathered}
\relax [[n,k-h,\delta;n-k-h]]_3,\\
\delta=
\begin{cases}
d, & h=k,\\
\min\{\operatorname{wt}(x):x\in C\setminus\HullH(C)\}, & h<k.
\end{cases}
\end{gathered}
\end{equation}

In our search for quantum codes with new parameters, we consider only classical codes of minimum distance $d\geq2$. Every nonzero code satisfying this condition is a
non-coordinate subspace, so Corollary~\ref{cor:all-hermitian}
applies. The following corollary gives the resulting qutrit EAQECC parameters from the classical parameters alone.

\begin{corollary}\label{cor:qutrit-hull-one}
If an $[n,k,d]_9$ linear code exists with $1\leq k<n$ and
$d\geq2$, then there exists a qutrit EAQECC with parameters
\[
[[n,k-1,\geq d;n-k-1]]_3.
\] 
\end{corollary}

\begin{proof}
By \cite{carlet2018b}, such a code has a monomially equivalent
Hermitian LCD representative. This representative has minimum
distance $d\geq2$, whereas every nonzero coordinate subspace has
minimum distance $d=1$. Corollary~\ref{cor:all-hermitian} therefore
gives a monomially equivalent code $D$ with $\dim\HullH(D)=1$.
Monomial equivalence preserves $n$, $k$, and $d$, so
\eqref{eq:qutrit-hull-construction} gives the stated parameters.
\end{proof}

To evaluate the performance of EAQECCs, we use the following criterion from \cite {li2026}.
\begin{definition}[{\cite[Sec.~I-B]{li2026}}]\label{partial-order}
An $[[n_1,\kappa_1,\delta_1;c_1]]_q$ EAQECC $Q_1$
has improved parameters compared with an
$[[n_2,\kappa_2,\delta_2;c_2]]_q$ EAQECC $Q_2$ if
\[
n_1\leq n_2,\qquad \kappa_1\geq\kappa_2,\qquad
\delta_1\geq\delta_2,\qquad c_1\leq c_2,
\]
with at least one of these inequalities being strict.
\end{definition} 

We scan  all $630$ entries in Grassl's table of
$\mathbb F_9$-linear codes \cite{grassl2026} with $1\leq k<n\leq36$ and a listed distance lower bound $d\geq2$. 
We restrict to length $n\leq36$ since this is the largest length in Grassl's qutrit EAQECC  table used for the
comparison. 
For each classical entry, Corollary~\ref{cor:qutrit-hull-one}
guarantees an EAQECC with parameters $[[n,k-1,\geq d;n-k-1]]_3$.

We compare the resulting parameters with all listed qutrit entries in Grassl's table and in Tables~V and~VII of \cite{li2026} using Definition~\ref{partial-order}, with each benchmark distance taken at its listed lower bound.
For an obtained EAQECC $[[n,\kappa,\geq d;c]]_3$ and an entry
$[[n',\kappa',d_{\mathrm L}
\text{--}d_{\mathrm U};c']]_3$ in Grassl's table, we define
\[
\Delta n=n-n',\qquad
\Delta\kappa=\kappa-\kappa',\qquad
\Delta d_{\mathrm L}=d-d_{\mathrm L},\qquad
\Delta c=c-c'.
\]
The changes are read together. For example, $\Delta n<0$ and
$\Delta c>0$ indicate a trade-off between length and entanglement.

This scan yields $51$ EAQECCs with new parameters,   reported in Tables~\ref{tab:qutrit-improvements} and~\ref{tab:qutrit-incomparable}.
Each of the $22$ entries in
Table~\ref{tab:qutrit-improvements} strictly improve on the
indicated Grassl entry. In every row, $\Delta n\leq0$,
$\Delta\kappa\geq0$, $\Delta d_{\mathrm L}\geq0$, and
$\Delta c\leq0$, with at least one strict inequality.
The EAQECCs in Table~\ref{tab:qutrit-incomparable} are also new and have
parameter sets incomparable with every entry in Grassl's qutrit EAQECC
table under Definition~\ref{partial-order} when distances are compared
at their lower bounds.

For the codes in these tables, Corollary~\ref{cor:qutrit-hull-one} guarantees the distance lower bound $\delta\geq d$.
For each row, we verified in MAGMA that the classical code used in the construction has a one-dimensional Hermitian hull and contains a codeword of weight $d$ outside that hull, so \eqref{eq:qutrit-hull-construction} gives $\delta=d$.

\begin{table}[H]
\centering
\scriptsize
\setlength{\tabcolsep}{4pt}
\begin{tabular}{@{}ccccrrrr@{}}
\hline
No. & Classical code & EAQECC obtained & Grassl table
& $\Delta n$ & $\Delta\kappa$ & $\Delta d_{\mathrm L}$ & $\Delta c$ \\
\hline
1  & $[13,4,9]_9$   & $[[13,3,9;8]]_3$    & $[[13,3,9\text{--}10;9]]_3$    & --   & --   & --   & $-1$ \\
2  & $[14,4,10]_9$  & $[[14,3,10;9]]_3$   & $[[14,3,10\text{--}11;10]]_3$  & --   & --   & --   & $-1$ \\
3  & $[17,7,10]_9$  & $[[17,6,10;9]]_3$   & $[[17,6,10\text{--}11;10]]_3$  & --   & --   & --   & $-1$ \\
4  & $[19,9,10]_9$  & $[[19,8,10;9]]_3$   & $[[19,8,10\text{--}11;10]]_3$  & --   & --   & --   & $-1$ \\
5  & $[22,3,18]_9$  & $[[22,2,18;18]]_3$  & $[[30,0,18\text{--}25;18]]_3$  & $-8$ & $+2$ & --   & --   \\
6  & $[24,8,14]_9$  & $[[24,7,14;15]]_3$  & $[[24,7,14\text{--}17;16]]_3$  & --   & --   & --   & $-1$ \\
7  & $[26,3,22]_9$  & $[[26,2,22;22]]_3$  & $[[33,2,22\text{--}31;24]]_3$  & $-7$ & --   & --   & $-2$ \\
8  & $[27,3,23]_9$  & $[[27,2,23;23]]_3$  & $[[34,2,23\text{--}32;24]]_3$  & $-7$ & --   & --   & $-1$ \\
9  & $[28,3,24]_9$  & $[[28,2,24;24]]_3$  & $[[34,2,23\text{--}32;24]]_3$  & $-6$ & --   & $+1$ & --   \\
10 & $[28,4,22]_9$  & $[[28,3,22;23]]_3$  & $[[33,3,22\text{--}30;24]]_3$  & $-5$ & --   & --   & $-1$ \\
11 & $[28,11,15]_9$ & $[[28,10,15;16]]_3$ & $[[28,10,15\text{--}18;17]]_3$ & --   & --   & --   & $-1$ \\
12 & $[29,4,23]_9$  & $[[29,3,23;24]]_3$  & $[[33,3,22\text{--}30;24]]_3$  & $-4$ & --   & $+1$ & --   \\
13 & $[30,5,22]_9$  & $[[30,4,22;24]]_3$  & $[[33,4,22\text{--}29;24]]_3$  & $-3$ & --   & --   & --   \\
14 & $[31,6,22]_9$  & $[[31,5,22;24]]_3$  & $[[33,5,22\text{--}28;24]]_3$  & $-2$ & --   & --   & --   \\
15 & $[31,19,9]_9$  & $[[31,18,9;11]]_3$  & $[[31,18,9\text{--}14;13]]_3$  & --   & --   & --   & $-2$ \\
16 & $[32,20,9]_9$  & $[[32,19,9;11]]_3$  & $[[32,19,9\text{--}14;13]]_3$  & --   & --   & --   & $-2$ \\
17 & $[33,17,12]_9$ & $[[33,16,12;15]]_3$ & $[[33,16,12\text{--}17;16]]_3$ & --   & --   & --   & $-1$ \\
18 & $[33,21,9]_9$  & $[[33,20,9;11]]_3$  & $[[33,20,9\text{--}14;13]]_3$  & --   & --   & --   & $-2$ \\
19 & $[34,19,11]_9$ & $[[34,18,11;14]]_3$ & $[[34,18,11\text{--}16;15]]_3$ & --   & --   & --   & $-1$ \\
20 & $[34,22,9]_9$  & $[[34,21,9;11]]_3$  & $[[34,21,9\text{--}14;13]]_3$  & --   & --   & --   & $-2$ \\
21 & $[35,19,12]_9$ & $[[35,18,12;15]]_3$ & $[[35,18,12\text{--}17;16]]_3$ & --   & --   & --   & $-1$ \\
22 & $[35,23,9]_9$  & $[[35,22,9;11]]_3$  & $[[35,22,9\text{--}14;13]]_3$  & --   & --   & --   & $-2$ \\
\hline
\end{tabular}
\caption{Qutrit EAQECCs that strictly improve on the indicated Grassl
entries when the comparison uses Grassl's distance lower bounds.}
\label{tab:qutrit-improvements}
\end{table}

\begin{table}[H]
\centering
\scriptsize
\begin{tabular}{@{}ccc@{}}
\hline
No. & Classical code & EAQECC obtained \\
\hline
23 & $[23,3,19]_9$ & $[[23,2,19;19]]_3$ \\
24 & $[24,3,20]_9$ & $[[24,2,20;20]]_3$ \\
25 & $[25,3,21]_9$ & $[[25,2,21;21]]_3$ \\
26 & $[26,4,20]_9$ & $[[26,3,20;21]]_3$ \\
27 & $[27,4,21]_9$ & $[[27,3,21;22]]_3$ \\
28 & $[30,3,25]_9$ & $[[30,2,25;26]]_3$ \\
29 & $[30,4,24]_9$ & $[[30,3,24;25]]_3$ \\
30 & $[31,3,26]_9$ & $[[31,2,26;27]]_3$ \\
31 & $[31,4,25]_9$ & $[[31,3,25;26]]_3$ \\
32 & $[31,5,23]_9$ & $[[31,4,23;25]]_3$ \\
33 & $[32,3,27]_9$ & $[[32,2,27;28]]_3$ \\
34 & $[32,4,26]_9$ & $[[32,3,26;27]]_3$ \\
35 & $[32,5,24]_9$ & $[[32,4,24;26]]_3$ \\
36 & $[33,3,28]_9$ & $[[33,2,28;29]]_3$ \\
37 & $[33,4,27]_9$ & $[[33,3,27;28]]_3$ \\
38 & $[33,5,25]_9$ & $[[33,4,25;27]]_3$ \\
39 & $[33,6,23]_9$ & $[[33,5,23;26]]_3$ \\
40 & $[34,3,29]_9$ & $[[34,2,29;30]]_3$ \\
41 & $[34,4,28]_9$ & $[[34,3,28;29]]_3$ \\
42 & $[34,5,26]_9$ & $[[34,4,26;28]]_3$ \\
43 & $[34,6,24]_9$ & $[[34,5,24;27]]_3$ \\
44 & $[35,3,30]_9$ & $[[35,2,30;31]]_3$ \\
45 & $[35,4,29]_9$ & $[[35,3,29;30]]_3$ \\
46 & $[35,6,25]_9$ & $[[35,5,25;28]]_3$ \\
47 & $[36,3,31]_9$ & $[[36,2,31;32]]_3$ \\
48 & $[36,4,30]_9$ & $[[36,3,30;31]]_3$ \\
49 & $[36,5,27]_9$ & $[[36,4,27;30]]_3$ \\
50 & $[36,6,26]_9$ & $[[36,5,26;29]]_3$ \\
51 & $[36,7,24]_9$ & $[[36,6,24;28]]_3$ \\
\hline
\end{tabular}
\caption{New qutrit EAQECCs obtained from Grassl's
$\mathbb F_9$-linear codes.}
\label{tab:qutrit-incomparable}
\end{table}

\section{Conclusion}

In this paper, we used the orthogonal projection matrix of an LCD representative to describe how the Hermitian hull dimension changes under coordinate rescaling. 
This approach yields a complete classification of rigid Hermitian LCD codes. 
It also shows that any non-coordinate Hermitian LCD code over
$\mathbb F_{q^2}$ can be given a one-dimensional Hermitian hull by
rescaling at most two coordinates for $q\geq4$ and at most three for $q=3$.
We also bounded the maximum attainable Hermitian hull dimension in terms
of a standard-form generator matrix and showed that any uniform upper
bound on the minimum number of coordinates that must be rescaled to
attain hull dimension $h$ grows at least quadratically in $h$.
We obtained analogous rigidity and rescaling results for Euclidean LCD codes over fields of even order $q\geq 4$.
Applying the Hermitian result over $\mathbb F_9$ to known linear codes, we obtained $51$ qutrit EAQECCs with new parameters, $22$ of which strictly improve on corresponding entries in Grassl's table.

A natural direction for future work is to classify rigid Euclidean LCD codes over fields of odd order and determine how many coordinate rescalings are needed to obtain a one-dimensional hull when one exists.

\section*{Acknowledgment}
K. Abdukhalikov was supported by UAE University grant G00005533.

\end{document}